# Architecture-Driven Medical Device Threat Modeling Using the Ten-Layer Rubric

Jeffrey S. Chavis
Johns Hopkins University Applied Physics Laboratory
Laurel, MD, USA
Jeffrey.Chavis@jhuapl.edu

Daniel P. Syed
Formerly with Johns Hopkins University
Applied Physics Laboratory, Laurel, MD, USA
dpsyed@yahoo.com

Shelby A. Thomas
Johns Hopkins University Applied Physics Laboratory
Laurel, MD, USA
Shelby.Thomas@jhuapl.edu

Mayalen Brock
Johns Hopkins University Applied Physics Laboratory
Laurel, MD, USA
Mayalen.Brock@jhuapl.edu

**Abstract—The Ten-Layer Rubric (10LR) provides a systems engineering methodology for decomposing complex information systems spanning multiple enterprise boundaries. This paper extends the 10LR to architecture-driven threat modeling for connected medical device ecosystems. Building upon previously published research, the proposed approach addresses all four fundamental threat-modeling questions while complementing established threat-modeling methodologies. A structured workflow links architectural decomposition, threat identification, dependency analysis, mitigation allocation, and verification planning. Two hypothetical physiological monitoring use cases illustrate the approach across wearable devices, personal area networks, edge computing, exercise equipment control, and cloud services. A directed dependency model quantifies the fraction of six modeled operational activities potentially affected by loss of selected components. Under the stated single-session assumptions, the worked example distinguishes shared dependencies affecting five or six activities from localized dependencies affecting two. Weighted dependency analysis further demonstrates how components with equivalent operational exposure can differ in modeled mission importance. A threat-to-mission traceability matrix connects selected threats and failures to proposed security requirements, responsible parties, and verification criteria. An artificial intelligence and machine learning (AI/ML) extension illustrates how the methodology can accommodate emerging architectures. The proposed approach provides a structured foundation for connecting cybersecurity analysis to operational capabilities and mission objectives across enterprise boundaries. The results demonstrate internal feasibility and traceability within the illustrative model; they are not evidence of clinical performance, measured risk, or superiority over alternative methods.**

## I. INTRODUCTION

Increased interoperability, computational capability, cloud computing, and artificial intelligence (AI) and machine learning (ML) are transforming information technology architectures. Standardized interfaces, including application programming interfaces (APIs), allow components and services from different organizations to function as an Enterprise-of-Enterprises (EoE). Greater device autonomy and reliance on shared software and cloud infrastructure create dependencies that cross organizational, technological, and trust boundaries.

These capabilities introduce cybersecurity, privacy, and safety concerns. A compromise of a shared service may affect multiple devices or enterprises, while a failure of an apparently minor supporting component can disrupt an operational capability. In connected medical device ecosystems, understanding the relationship between a technical threat and its effect on intended system use is particularly important. An architectural view is therefore needed that exposes both interfaces and the dependencies between technical components, human activities, and mission objectives.

The Johns Hopkins University Applied Physics Laboratory (JHU/APL) developed the Ten-Layer Rubric (10LR) to support architectural decomposition and analysis of complex EoE systems. The foundational 2023 SysCon paper [1] describes its use in enterprise architecture, mission dependency modeling, and mission/enterprise service interfaces, and includes a notional healthcare mapping. The present work builds on that foundation rather than reintroducing the rubric or mission dependency modeling as new concepts.

This paper addresses the following research question: how can a 10LR architecture be transformed into a repeatable, mission-oriented threat-modeling artifact that supports threat identification, mitigation allocation, and verification planning? The Threat Modeling Manifesto [2] and the MITRE Playbook for Threat Modeling Medical Devices [3] provide the organizing questions. The February 2026 FDA guidance [4] further motivates disciplined cybersecurity design and documentation for devices with cybersecurity risk. The proposed method supports these engineering activities but does not establish regulatory compliance.

The contributions are: (1) a repeatable 10LR-based workflow integrating the four threat-modeling questions; (2) an explicit dependency-based exposure metric and worked example linking technical components to operational activities; and (3) a layer-specific traceability artifact connecting selected threats, mission effects, mitigation requirements, enterprise responsibilities, and proposed verification. These contributions are demonstrated in two connected physiological monitoring use cases; their value is assessed through internal consistency and an illustrative sensitivity analysis, not a clinical trial or a controlled comparison.

## II. BACKGROUND AND RELATED WORK

### *A. The Ten-Layer Rubric*

The 10LR is a taxonomy and architecture breakdown structure for decomposing an enterprise, domain, or information system into logical layers. It combines the top-down operational orientation of systems engineering with an infrastructure view inspired by the Open Systems Interconnection (OSI) model [1]. Layers 10–8 capture mission, operational capabilities and processes, and people and activities. Layers 7–1 represent applications and data, software frameworks, software/data services, computing and storage platforms (including operating systems), network services, connectivity, and facilities. The information, security, and management verticals in [1] apply across the layers.

Table I summarizes the layer names and their interpretation for the connected-device scenario. The original numbering and top-down dependency structure are preserved; terminology is shortened for the medical device application. Layer 6 identifies reusable frameworks and interface contracts; Layer 5 identifies common services used by applications; Layer 4 identifies the computing platform and its operating system. Network protocols and physical communication links are distinguished at Layers 3 and 2, respectively. This explicit separation is particularly useful where software components and services are shared by multiple manufacturers or system operators.

TABLE I. 10LR LAYERS AND CONNECTED-DEVICE INTERPRETATION

| Layer | Interpretation in the illustrative architecture |
| --- | --- |
| 10 Mission | Safe and effective exercise management; protection of sensitive data |
| 9 Operational capabilities and processes | Monitoring, analysis and adjustment of exercise |
| 8 Activities and people | Measurement, transfer, analysis, control and human review |
| 7 Applications and data | Monitor, exercise analysis and control applications; physiological data |
| 6 Software frameworks | Manufacturer frameworks and device integration APIs |
| 5 Software/data services | Authentication, cloud and common software services |
| 4 Computing/storage platforms | Embedded processors, end-user device (EUD), cloud platforms and operating systems |
| 3 Network services | Bluetooth and Internet protocols |
| 2 Connectivity services | Radio-frequency (RF), cellular and Wi-Fi links |
| 1 Facility services | Batteries, power and supporting physical environment |

### *B. Medical Device Threat Modeling*

Medical device threat modeling includes system characterization, threat identification, treatment, and evaluation [2], [3]. The literature surveys multiple approaches to Internet of Medical Things (IoMT) risk assessment [5]. Stine et al. [6] combine security assessment and potential patient impact in a cyber risk score. Akinbi and Paul Raj [7] use threat modeling and empirical security assessment of portable electrocardiogram (ECG) ecosystems. Kwarteng and Cebe [8] develop and evaluate a medical-device-specific threat-modeling approach. These studies illustrate complementary ways to reason about cyber risks and safety. In contrast, the present work is concerned with organizing an EoE architecture so that existing threat analysis can be tied explicitly to the operational and mission layers.

STRIDE (spoofing, tampering, repudiation, information disclosure, denial of service, and elevation of privilege) offers a threat taxonomy commonly applied to data flow diagrams (DFDs) [9]. DFDs represent processes, data stores, entities, flows, and trust boundaries. They can also be supplemented by dependency and mission views. The 10LR does not replace DFDs, STRIDE, attack trees, or medical device safety risk management. It provides a consistent decomposition and traceability structure for applying those techniques and identifying common supporting dependencies. MITRE ATT&CK [10] can supplement adversarial technique identification when applicable; it is not a comprehensive catalog of device hazards or all mitigations.

## III. 10LR-BASED THREAT MODELING METHOD

The four threat-modeling questions [2], [3] are used as the organizing structure: characterize the system, identify what can go wrong, determine how to address the threats, and assess the adequacy of the analysis. Architectural decomposition primarily answers the first question. Here, the 10LR architecture is extended into a traceable engineering workflow that supports all four questions.

The workflow begins with a system boundary and intended use. For each use case, identify the Layer 10 objective, Layer 9 capability, and Layer 8 activities and actors. Assign identifiers to activities, technical elements, interfaces, and responsible enterprises; then model the supporting Layers 1–7. Draw data flows separately from dependency relationships, since the latter may include power, authorization, hosting, and other services that do not carry application data.

Next, identify adverse events for each component, interface and relevant activity. Apply STRIDE to malicious events and explicitly consider unintentional failures (e.g., loss of power or connectivity) in coordination with safety risk analysis. Distinguish the threat or failure event from the resulting operational or mission consequence. Record the affected architectural element, layer, data or control flow, and trust boundary where relevant.

Trace potential impacts through the dependency model described in Section V. Allocate a proposed requirement to the responsible component or enterprise and identify an appropriate verification activity with observable pass criteria. For each threat record, preserve the links to the affected activity, relevant mission objective, requirement, owner, and test. Review the resulting artifacts for coverage, inconsistencies, unsupported assumptions, unassigned responsibilities, and residual risks.

Revisit the model whenever the system boundary, interfaces, software, or mission requirements change.

The output of the method is a set of linked artifacts rather than a single score: an architectural view, an adverse-event register, a dependency model, and a threat-to-mitigation-to-verification traceability matrix. The worked example demonstrates the first three stages and verification planning; execution of verification and formal residual-risk acceptance require an implemented system and accountable stakeholders.

## IV. CONNECTED DEVICE ARCHITECTURE AND USE CASES

### *A. Notional System and Enterprise Boundaries*

The hypothetical scenario assumes a sports franchise contracts a training provider for athlete conditioning. Wearable physiological sensors collect measurements during exercise, and a personal EUD and cloud services analyze the data to optimize training. An exercise machine can receive commands from the EUD; authorized personnel can review measurements and propose adjustments using a portal. Fig. 1 depicts the system. This is a notional connected physiological monitoring and exercise-control architecture, not a claim that the pictured equipment is a regulated medical device. Its interfaces and dependencies are analogous to those found in remotely monitored rehabilitation and connected care; actual device status depends on intended use [11].

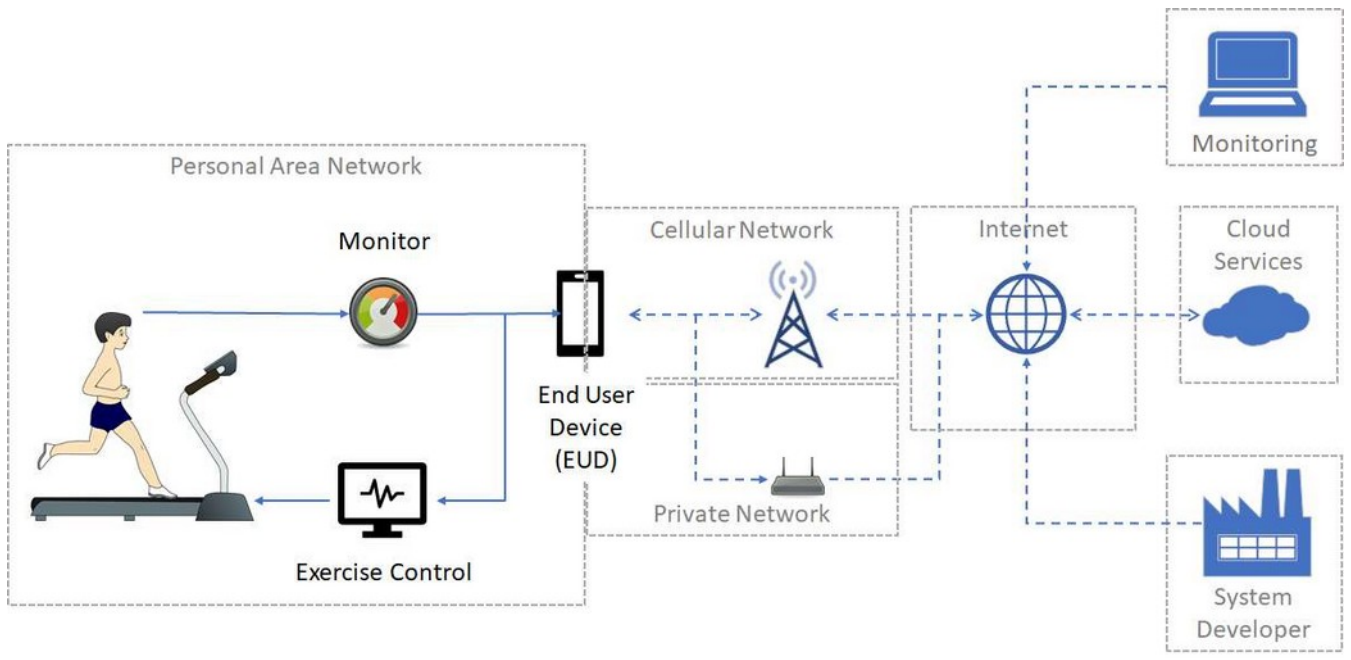

Fig. 1. Hypothetical physical training system and connected services.

The architecture spans multiple enterprises: the monitor and exercise equipment manufacturers, EUD and network service providers, cloud service provider, training provider, and sports franchise. These organizations may share responsibility for the confidentiality, integrity, and availability of services and data. For example, a manufacturer may maintain a device interface while a training provider operates an application that depends upon it. Boundaries in the figures are not proof of isolation; they are notional areas of responsibility that must be confirmed when applying the method to an actual system.

### *B. Use Case 1: Personal Area Network*

The first use case focuses on the personal area network (PAN) in Fig. 1. A wearable monitor collects physiological data and transmits them to an exercise analysis application hosted on the athlete’s EUD. The application can request changes to exercise machine operation. Fig. 2 decomposes the system into infrastructure and software (Layers 1–7), with the actor from Layer 8 shown for context. Red dashed lines indicate notional trust boundaries.

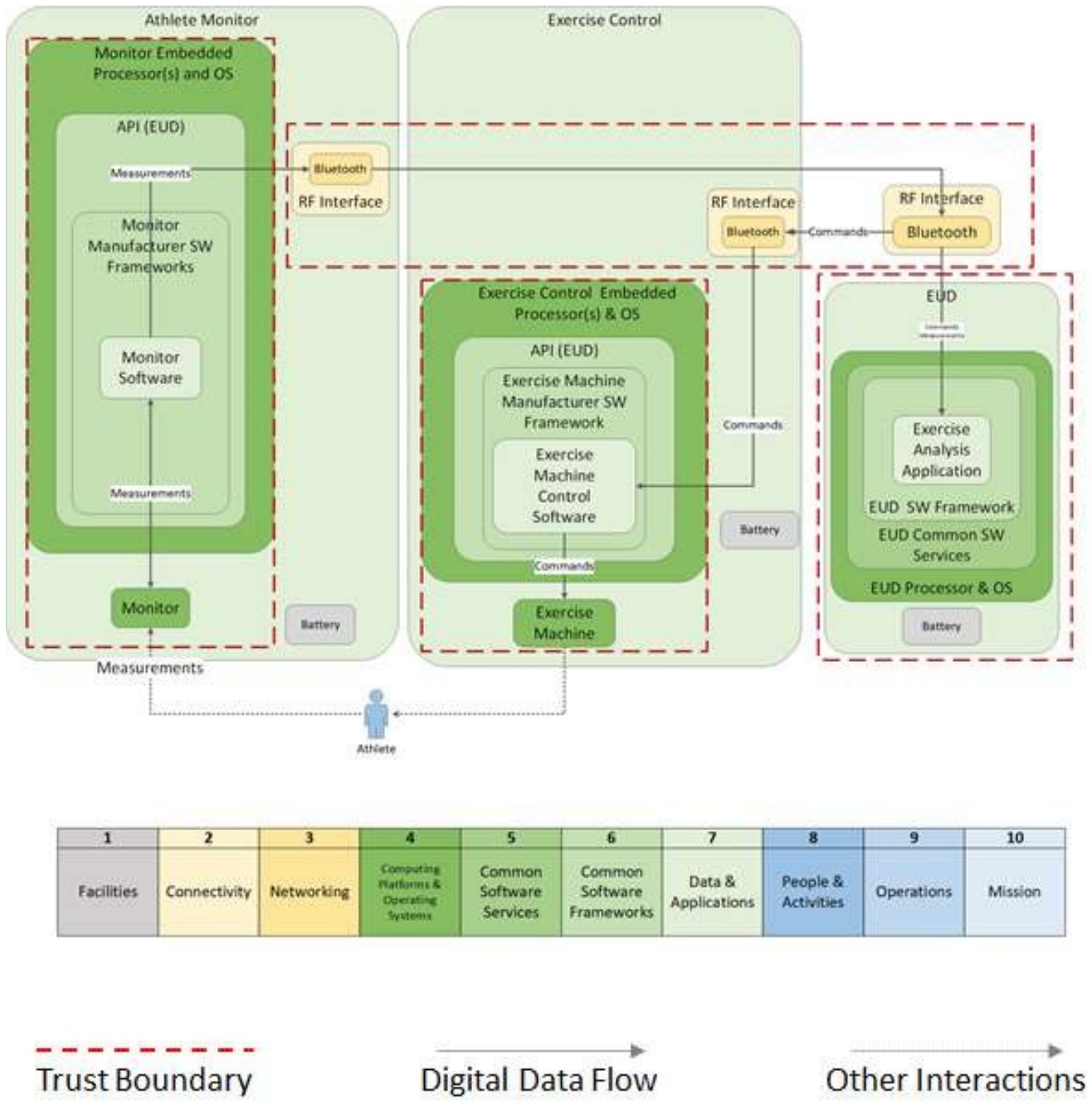

Fig. 2. Layered physical and software view of the PAN.

Fig. 3 provides the complementary functional view: the mission (Layer 10), a monitoring and exercise-adjustment capability (Layer 9), and the activity sequence (Layer 8). The original five activities are: collect a measurement, transfer data to the EUD, analyze data, update exercise machine software, and apply the change to the exercise machine. The model links those activities to supporting elements in Layers 1–7.

For example, measurement collection depends on the wearable sensor, processor, operating system, software, and power. Transfer and subsequent analysis depend on the sensor interface, the EUD and its software framework, and the Bluetooth connection. These shared structures are visible at distinct layers and may support several activities. The functional view therefore complements the physical view: the former identifies mission-related dependencies; the latter exposes connectivity and organizational boundaries.

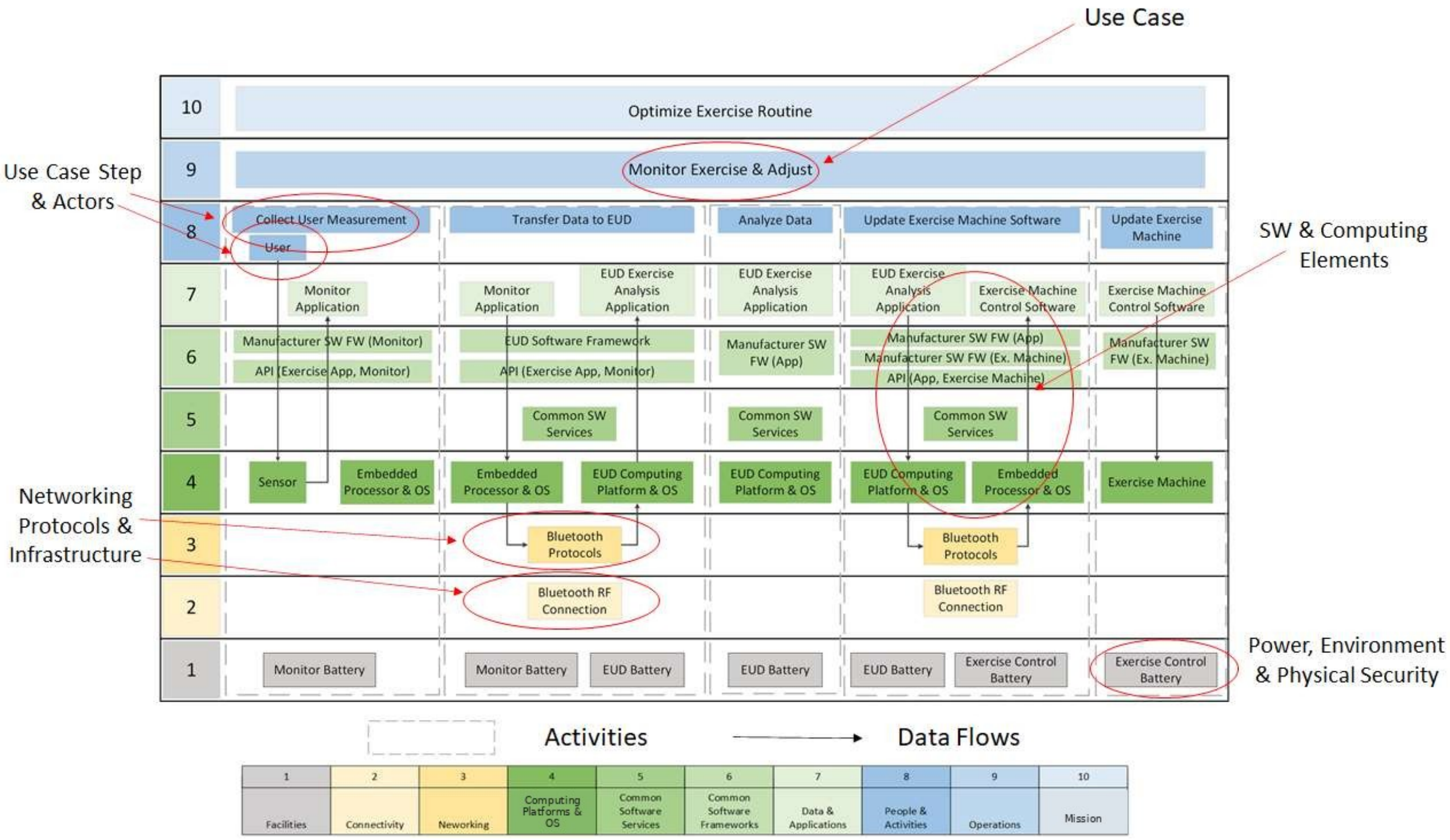

Fig. 3. Functional ten-layer model of the PAN use case: mission, capability, activities, and supporting elements.

## *C. Use Case 2: Cloud Connectivity and Analysis*

The second use case expands the architecture beyond the PAN. The EUD sends physiological data to cloud services where authorized personnel can review the data and use analytical tools to propose changes to training. Changes are returned to the EUD and, when authorized, passed to exercise equipment. Fig. 4 describes the infrastructure view spanning the EUD, cellular or local networking, Internet, cloud services, and remote monitoring and development platforms.

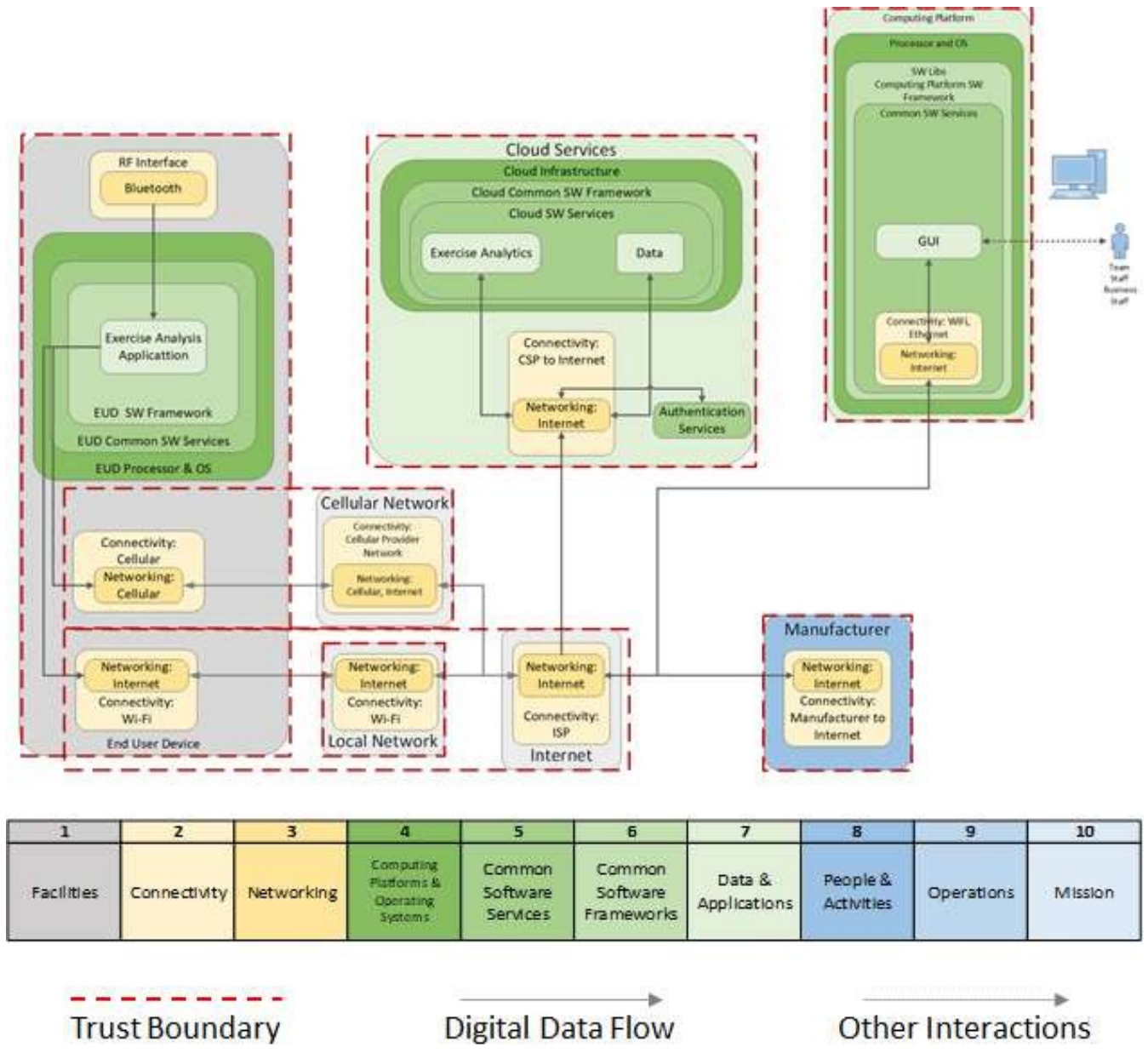

Fig. 4. Infrastructure view of the EUD-to-cloud architecture (Layers 1–7).

Fig. 5 adds the mission, capability and seven use-case steps. It emphasizes the dependencies supporting the collection, transfer, cloud analysis, and return of exercise updates. Layers 4–6 distinguish computing platforms, common software services, and software frameworks. Their reuse across applications may create common-mode dependencies, even when the application-level functions appear independent. These dependencies should be assessed explicitly rather than assuming that a particular layer is inherently more vulnerable.

The cloud path introduces dependencies on Internet connectivity and remote authentication that are not necessary to all local operations. This distinction is important for resilience engineering: a disconnected system may lose remote review while retaining some local capability, depending on the actual design and safety requirements. For the illustrative numerical analysis, local and cloud-originated updates are modeled as separate activity paths.

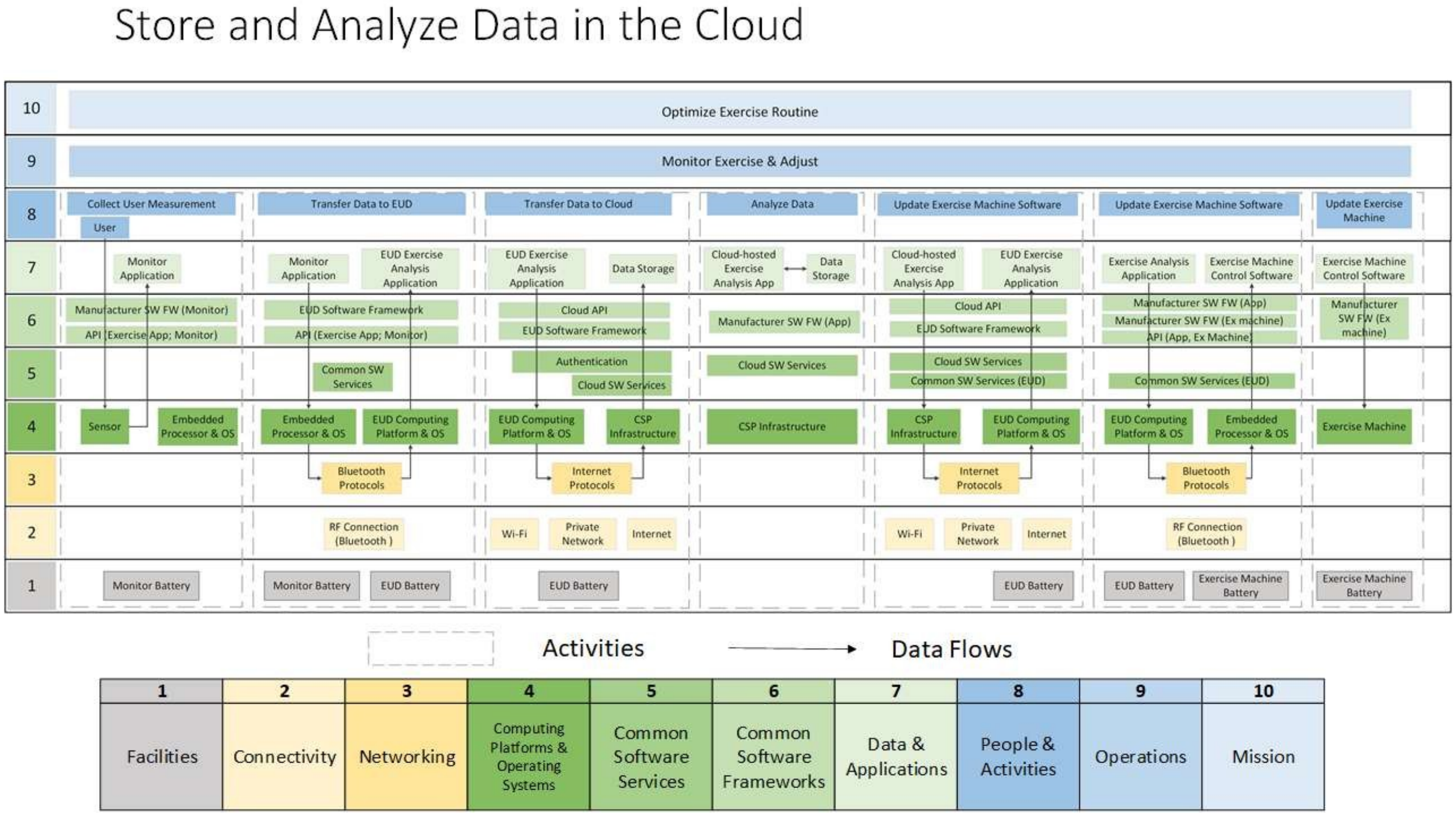

Fig. 5. Functional ten-layer model of cloud connectivity and analysis.

## V. ANALYTICAL EVALUATION AND RESULTS

### *A. Layer-Specific Threat Identification*

Table II maps representative malicious threats and unintentional failure events to selected 10LR elements. The upper two layers represent operational and mission consequences, not independent component vulnerabilities. The distinction between a Layer 3 protocol event and a Layer 2 RF connectivity failure is explicit; physical loss of power at Layer 1 may affect multiple higher-layer activities. Table II is a nonexhaustive register; STRIDE categories are named for illustrative malicious events, while accidental faults are identified separately.

TABLE II. REPRESENTATIVE LAYER-SPECIFIC THREATS AND FAILURES

| Layer and element | Representative event or consequence |
| --- | --- |
| 10 Mission | Unsafe or ineffective exercise management; unauthorized disclosure |
| 9 Monitor/adjust capability | Monitoring or adjustment interrupted or unreliable |
| 8 User/operator | Spoofing of user identity; accidental credential mishandling |
| 7 Control application | Tampering with settings; repudiation of commands |
| 6 Monitor/control APIs | Tampering with data/commands; accidental interface failure |
| 5 Authentication service | Elevation of privilege or denial of service |
| 4 Mobile/embedded OS | Elevation of privilege; accidental platform failure |
| 3 Bluetooth protocol | Information disclosure or tampering |
| 2 Bluetooth RF link | Denial of service or accidental signal loss |
| 1 EUD/monitor battery | Accidental power depletion; dependent functions interrupted |

The layer separation in the model allows analysts to distinguish an application-specific event from a failure or compromise of a shared interface, operating system, or authentication service. The potential consequences can then be traced to all dependent activities, including activities operated by another enterprise. Conventional architecture views can expose the same risks when sufficiently detailed; the 10LR makes the decomposition categories and the link to higher-level objectives explicit.

### *B. Dependency-Based Operational Exposure*

Let $G = (V, E)$ be a directed graph of the architecture. $V$ contains components, activities, capabilities, and mission objectives; each node has an associated layer $L(v)$ in $\{1, \ldots, 10\}$. A directed edge $(u, v)$ in $E$ means $v$ depends on $u$ for the modeled function. These are dependency edges, not network data-flow edges or attack paths. A threat record is associated with the element affected by the event; reachable operational nodes identify possible consequences of loss or integrity degradation under the modeled assumptions.

Let $A = \{A1, \ldots, Am\}$ be the selected Layer 8 activities, and let $D_{ij} = 1$ when a path from component $i$ to activity $j$ exists in $G$, and 0 otherwise. Define unweighted dependency exposure $I_i$ and weighted exposure $I_i^w$ as follows:

$$I_i = (\Sigma_j D_{ij}) / m \tag{1}$$

$$I_i^w = (\Sigma_j w_j D_{ij}) / (\Sigma_j w_j) \tag{2}$$

The summation index $j$ runs from 1 to $m$ and all activity weights $w_j$ are positive. Both measures are normalized to [0, 1]. Equation (1) indicates the fraction of modeled activities potentially affected by loss of a component. Equation (2) assigns relative mission importance to those activities. Neither metric estimates attack likelihood, clinical harm, severity, or overall security risk. They are screening indicators for architectural dependencies, not replacements for safety risk assessment.

### *C. Worked Numerical Example*

For a compact demonstration, the activity steps in Figs. 3 and 5 are consolidated into six nonduplicate analytical activities: A1 collect physiological measurements; A2 transfer measurements to the EUD; A3 analyze measurements locally; A4 apply a local exercise adjustment (combining software update and machine response); A5 conduct cloud analysis and authorized review; and A6 apply a cloud-originated exercise adjustment. The two branches model alternative operational workflows, not simultaneous required clinical actions.

The scenario assumes a single session requiring fresh physiological measurements, no substitute sensor, redundant EUD or alternate network path, and no local cached or manual substitute that restores the modeled function. Both adjustment paths use a common exercise-control API. Cloud analysis/review requires the Internet network service and authorized access. These are simplifying analytical assumptions about the notional system, not measured device characteristics.

The selected component set and the full edge list for the reduced graph are given in Tables III and IV. Reachability is calculated by starting at each component and following its outgoing dependency edges until no new nodes are encountered. This reduced graph is intentionally not an exhaustive decomposition of Figs. 3 and 5; it isolates the shared dependencies needed to reproduce the worked example.

TABLE III. DIRECT DEPENDENCY EDGES IN REDUCED GRAPH

| Source node(s) | Dependent node(s) |
| --- | --- |
| C1 monitor battery | A1 |
| A1; C2 EUD battery; C3 monitor RF link; C4 monitor API | A2 |
| A2 | A3, A5 |
| A3; C5 exercise-control API | A4 |
| C6 Internet service; C7 cloud authentication | A5 |
| A5; C5 exercise-control API | A6 |

Table IV reports the reachability matrix derived from the listed edges. For the unweighted case, $m = 6$. To illustrate sensitivity to activity priorities, weights (1, 1, 2, 3, 1, 3) are assigned to A1–A6, respectively, giving a sum of 11; both exercise adjustment activities receive the greatest illustrative importance. These weights are hypothetical and not clinically elicited.

TABLE IV. COMPUTED OPERATIONAL DEPENDENCY EXPOSURE

| Component (10LR layer) | A1 | A2 | A3 | A4 | A5 | A6 | I | Iw |
| --- | --- | --- | --- | --- | --- | --- | --- | --- |
| C1: Monitor battery (L1) | 1 | 1 | 1 | 1 | 1 | 1 | 6/6 | 11/11 |
| C2: EUD battery (L1) | 0 | 1 | 1 | 1 | 1 | 1 | 5/6 | 10/11 |
| C3: Monitor Bluetooth RF link (L2) | 0 | 1 | 1 | 1 | 1 | 1 | 5/6 | 10/11 |
| C4: Monitor integration API (L6) | 0 | 1 | 1 | 1 | 1 | 1 | 5/6 | 10/11 |
| C5: Exercise-control API (L6) | 0 | 0 | 0 | 1 | 0 | 1 | 2/6 | 6/11 |
| C6: Internet network service (L3) | 0 | 0 | 0 | 0 | 1 | 1 | 2/6 | 4/11 |
| C7: Cloud authentication service (L5) | 0 | 0 | 0 | 0 | 1 | 1 | 2/6 | 4/11 |

Note: 1 denotes a reachable activity; 0 denotes no path under the stated model. I and Iw are exact unweighted and weighted exposure fractions; L identifies the source layer. The activity definitions and direct edge list in Section V-C make the results reproducible.

The monitor battery (C1) reaches all six activities ($I = 1.00$). The EUD battery, monitor RF link, and monitor integration API (C2–C4) each reach five activities ($I = 0.83$). The exercise-control API, Internet service, and cloud authentication (C5–C7) each reach two ($I = 0.33$). The weighted example distinguishes the exercise-control API (6/11, 0.55) from the Internet and authentication services (4/11, 0.36), despite identical unweighted exposure. This demonstrates why the count of reachable activities alone does not establish mission importance. Activities A1–A4 support local monitoring and adjustment, while A1, A2, A5 and A6 support the remote capability (Layer 9). Both support the Layer 10 exercise-management mission. C1–C5 reach both capability branches; C6–C7 reach the remote branch only. Reachability does not establish complete mission failure.

As a sensitivity check, equal weights produce Eq. (1). Increasing the two adjustment weights from 3 to 4 while holding the remaining weights fixed yields a total of 13. The exercise-control API then scores 8/13 (0.62), and the cloud-only services score 5/13 (0.38). The ordering is unchanged under this perturbation, but the relative separation increases. In a real design, alternate dependencies, recovery behavior, and validated mission priorities must be modeled before using these metrics to allocate resources. A safe fallback may reduce harm without restoring a lost activity; the two outcomes should not be conflated.

### *D. Mitigation Allocation and Verification Planning*

The third threat-modeling question is addressed by tracing each selected event to the relevant mission or operational consequence and assigning a proposed control requirement. The fourth is addressed by checking traceability and defining observable verification criteria. The illustrative Table V extends the original component-to-threat mapping into a requirement and verification planning artifact. The owners are notional, and all verification activities are proposals rather than executed tests.

TABLE V. ILLUSTRATIVE THREAT-TO-MISSION, MITIGATION, AND VERIFICATION TRACEABILITY

| ID; source layer / element | Threat or failure; affected activities | Potential consequence | Proposed requirement; notional owner | Proposed verification / pass criterion |
| --- | --- | --- | --- | --- |
| T1; L6 / C4 monitor API | Measurement integrity failure; A2–A6 | Incorrect analysis or exercise decisions | R1: Validate origin, integrity and plausibility of measurements; device/EUD integrators | V1: Submit invalid and altered test data; rejected or flagged without automatic adjustment. |
| T2; L6 / C5 control API | Unauthorized or invalid command; A4, A6 | Unsafe adjustment of equipment | R2: Authorize commands and enforce approved bounds; equipment/EUD integrators | V2: Unauthorized or out-of-bounds commands rejected; equipment remains in specified safe state. |
| T3; L5 / C7 cloud authentication | Unauthorized access; A5, A6 workflow at risk | Privacy loss or unauthorized remote action | R3: Authenticate and authorize remote roles; cloud/training provider | V3: Unprivileged role cannot access protected data or approve changes. |
| T4; L2 / C3 RF link | Loss of connectivity; A2–A6 | Loss of fresh monitoring and dependent functions | R4: Detect stale data and loss of link; monitor/EUD integrators | V4: Simulate interruption; stale values flagged and prohibited automatic adjustments inhibited. |
| T5; L1 / C1 monitor battery | Power loss; A1–A6 | Monitoring interrupted | R5: Report low power and define safe response; monitor manufacturer/EUD integrator | V5: Simulate depletion; alert and specified safe response occur before invalid data are used. |
| T6; L3 / C6 Internet service | Internet unavailable; A5, A6 | Remote review and cloud-originated adjustment interrupted | R6: Detect outage and constrain remote commands; cloud/EUD integrators | V6: Disconnect Internet; remote operations unavailable and permitted local operations maintained. |

Note: All rows refer to the notional mission in Table I. Activity sets for availability failures follow Table IV; integrity and confidentiality cases identify potentially exposed workflow elements, not guaranteed functional loss. Requirements and verification criteria are illustrative and subject to system-specific safety review.

The matrix also provides a simple internal coverage check. Define $C_X = n_X/n_T$, where $n_T$ is the number of selected threat records and $n_X$ is the number linked to artifact type X. For the six deliberately selected rows of Table V, mission consequence, requirement, notional owner, and proposed verification link coverage are each 6/6. These are traceability-completeness counts for the constructed example; they do not indicate threat completeness, implemented control effectiveness, or test execution. No verification tests were performed. In practice, a reviewer should challenge missing threats, alternative paths, incomplete requirements, unassigned owners, and residual risks; accepted risks must be documented and reviewed by the responsible parties.

## VI. DISCUSSION AND LIMITATIONS

### *A. Relationship to Existing Threat Modeling*

A conventional DFD and STRIDE analysis is able to represent data flows, trust boundaries and threat categories; with additional annotations or models it may also express infrastructure and mission relationships. The 10LR-enhanced approach differs in making the ten decomposition categories, the mission-to-infrastructure hierarchy, and the associated dependency and traceability artifacts explicit. This is a structural comparison, not an experiment demonstrating that more threats are found.

TABLE VI. STRUCTURAL COMPARISON OF MODELING APPROACHES

| Dimension | DFD + STRIDE | 10LR-enhanced STRIDE |
| --- | --- | --- |
| Flows and trust boundaries | Explicit in DFD | Explicit in layered views |
| Shared frameworks and services | Depends on detail | Dedicated L5–L6 categories |
| Power / connectivity | When represented | Dedicated L1–L2 categories |
| Activity and mission links | Additional annotations or models | Explicit L8–L10 decomposition |
| Dependency exposure and verification | Requires added artifacts | Explicit linked graph and matrix in proposed workflow |

The numerical analysis establishes that the proposed graph and traceability artifacts can be constructed and evaluated for the notional use cases. It also shows that architecture-level criticality is not synonymous with component technical complexity. It does not establish that a 10LR-based analysis is more accurate, faster, or more complete than a conventional approach. A future controlled comparison should use identical boundaries, component inventories, threat taxonomy, and analyst effort, with a reference threat inventory and independently assessed coverage and traceability.

### *B. Extension to AI/ML-Enabled Architectures*

The hypothetical architecture accommodates analysis at the endpoint and in the cloud. AI/ML-enabled designs may separate training and inference; dependencies then include model artifacts, datasets, frameworks, deployment services, hardware resources, communications, and human oversight. NIST’s adversarial ML taxonomy [12] provides terminology for attacks and mitigations throughout the ML lifecycle. These additional components can be decomposed using the same 10LR layer definitions and linked to the activity and mission objectives that depend on them.

For example, a compromised training dataset or model artifact at Layer 7 may influence subsequent inference and exercise recommendations. Relevant proposed requirements include dataset and model provenance, controlled model release, integrity validation, and human oversight. The Layer 6 ML framework and Layer 5 model or data services introduce additional shared dependencies that should be represented explicitly. An evasion event affecting inference may require model-specific robustness testing and an appropriate safe response; the acceptable behavior must be determined by the intended use and safety requirements. This extension is conceptual: no model training, adversarial ML testing, or measured ML performance is reported.

### *C. Scope and Limitations*

The demonstration is based on a hypothetical architecture, not an operational medical device or patient population. Its dependency graph, activity weights, and proposed controls are transparent analytical assumptions. Reachability identifies possible effects; it does not represent probabilities, dynamic system states, redundant or conditional dependencies, clinical risk severity, or the effectiveness of mitigations. A complete system analysis must address those aspects and coordinate cybersecurity with product safety and risk management. The method supports architecture and documentation activities relevant to FDA guidance [4], but is not a regulatory compliance determination.

The structural comparison and traceability counts are internal illustrations rather than independent validation. The proposed workflow should be evaluated using representative operational architectures, expert-reviewed dependency and threat inventories, and comparison with other approaches. Future work may extend the dependency model to conditional and redundant paths, model degradation and recovery, and integrate quantitative mission and safety criteria.

## VII. CONCLUSION

Building on the 2023 Ten-Layer Rubric methodology, this paper presents a structured application of the 10LR to architecture-driven threat modeling of connected medical device ecosystems. The hypothetical PAN and cloud use cases demonstrate how mission objectives and operational activities can be linked to infrastructure and software dependencies. A reproducible dependency-based exposure metric differentiates broadly shared from localized dependencies under explicit assumptions, and a traceability matrix links representative threats to proposed requirements, owners, and verification criteria. The approach complements established threat-modeling techniques and provides a common structure for reasoning about cross-enterprise cybersecurity responsibilities and mission consequences. The findings establish feasibility within the illustrative model and motivate evaluation on representative medical device systems.

## ACKNOWLEDGMENT

OpenAI ChatGPT was used to assist with manuscript restructuring, drafting and revising the abstract and Sections I–VII, literature identification, and development of the illustrative dependency analysis and traceability tables. The authors are responsible for verifying the technical content, assumptions, calculations, references, and conclusions.